\documentclass[%
 reprint,
 superscriptaddress,
 preprintnumbers,
 nofootinbib,
 amsmath,amssymb,
 aps,
]{revtex4-2}

\usepackage{graphicx}
\usepackage{subcaption}
\usepackage{orcidlink,soul}
\usepackage{dcolumn}
\usepackage{bm}
\usepackage{hyperref}
\hypersetup{
	colorlinks=true,
	linkcolor=blue,
	filecolor=magenta,      
	urlcolor=blue,
	citecolor=magenta
}
\usepackage{amsmath,amssymb,mathtools}
\usepackage{graphics,graphicx,tikz,tensor}
\usetikzlibrary{arrows,decorations.pathmorphing,decorations.markings,patterns,arrows.meta}
\usetikzlibrary{positioning, shapes, snakes, arrows}
\usepackage{soul}
\renewcommand{\l}{\left}
\renewcommand{\r}{\right}

\tikzset{
	graviton/.style={line width=.8pt, -latex,decorate, decoration={snake, segment length=4pt,amplitude=1.8pt, pre length=.1cm, post length=.25cm}},
	worldline/.style={gray, line width=1pt},
	worldlineBold/.style={black, line width=.6pt},
	zUndirected/.style={line width=1pt},
	zParticle/.style={line width=1pt,postaction={decorate},decoration={markings,mark=at position .6 with {\arrow[#1]{latex}}}},
	zParticleF/.style={line width=1pt,postaction={decorate}},
	cscalar/.style={line width=1pt,postaction={decorate},decoration={markings,mark=at position .6 with {\arrow[#1]{latex}}}},
	cscalar2/.style={line width=1pt,postaction={decorate},decoration={markings,mark=at position .8 with {\arrow[#1]{latex}}}},
	photon/.style={line width =.8pt, decorate, decoration={snake, segment length=4pt, amplitude=1.8pt,  pre length=.1cm, post length=.1cm}}
}

\begin{document}


\title{Memory at the Horizon}

\author{Andrea Cipriani\,\orcidlink{0009-0005-8456-9126}}
\affiliation{Friedrich-Schiller-Universit\"at Jena, Theoretisch-Physikalisches Institut, 07743 Jena, Germany}

\author{Laura Donnay\,\orcidlink{0000-0002-7099-0463}}
\affiliation{Service de Physique de l’Univers, Champs et Gravitation,
Université de Mons – UMONS, 20 place du Parc, 7000 Mons, Belgium}

\author{Carlo Heissenberg\,\orcidlink{0000-0001-5775-9526}}
\affiliation{Institut de Physique Th\'eorique, CEA, CNRS, Universit\'e Paris-Saclay, F-91191, Gif-sur-Yvette Cedex, France}

\author{Lorenzo Herres\,\orcidlink{0009-0001-8018-0886}}
\affiliation{Dipartimento di Fisica, Universit\`a di Cagliari, Cittadella Universitaria, 09042 Monserrato, Italy}
\affiliation{I.N.F.N, Sezione di Cagliari, Cittadella Universitaria, 09042 Monserrato, Italy}

\begin{abstract}
We study a black hole binary merger in the limit of extreme mass ratio and focus on the low-frequency gravitational field induced on the horizon of the heavy object. In this limit, the light object can be treated as a plunging probe and the induced field as a linear perturbation. Exploiting recent developments for solving the resulting Teukolsky equation on Schwarzschild background, we find that this process gives rise to a gravitational memory effect on the horizon. This memory can be interpreted as a transition between two horizon superrotation vacua plus an angle-independent mode associated with the area increase.
\end{abstract}

\maketitle

\section{Introduction}
At null infinity, the gravitational memory effect is the change in the gravitational field induced by the passage of a burst of gravitational radiation. It can be characterized as a jump in the time-domain waveform or as a $1/\omega$ pole in frequency domain, and it is reflected in a permanent change in the relative displacement of faraway freely falling test masses \cite{Zeldovich:1974gvh,Braginsky:1987kwo,Christodoulou:1991cr,Thorne:1992sdb,Blanchet:1992br}.
Memory effects are deeply connected to the presence of infinite-dimensional asymptotic symmetries at null infinity, as radiative vacua before and after the passage of the wave exactly differ by the action of a BMS supertranslation \cite{Ashtekar:2014zsa,Strominger:2014pwa}. Another type of memory effect, dubbed ``spin memory'', sourced by the flux of angular momentum, was also proposed and related to superrotation symmetries at null infinity \cite{Pasterski:2015tva}. Moreover, classical soft theorems  fix the early- and late-time tails of the waveform associated with universal leading logarithms $\omega^{n-1}(\log\omega)^n$ \cite{Saha:2019tub,Sahoo:2020ryf,Sahoo:2021ctw,Alessio:2024onn,Karan:2026jzs}. Prospects for measuring memory effects with gravitational-wave experiments were discussed in \cite{Lasky:2016knh,Hubner:2019sly,Boersma:2020gxx,Grant:2022bla,Gasparotto:2023fcg,Goncharov:2023woe,Inchauspe:2024ibs}, and are particularly promising for future detectors such as the Einstein Telescope \cite{Punturo:2010zz} or LISA \cite{LISA:2022kgy}. 

Black hole horizons are null hypersurfaces which also exhibit infinite-dimensional supertranslation and superrotation symmetries~\cite{Donnay:2015abr,Donnay:2016ejv}. Unlike at null infinity, where the universal structure of the conformal boundary leads to time-independent supertranslations, horizon supertranslations can generically be arbitrary functions of advanced time as well (see \cite{Ashtekar:2024bpi,Agrawal:2025fsv} for a comparison).  
The realization that black hole horizons possess such a rich set of symmetries has naturally raised the question of whether they could be related to a memory effect at the horizon, analogously to what happens at null infinity.
The work \cite{Donnay:2018ckb} (see also \cite{Bhattacharjee:2020vfb,Galoppo:2024vww,Bhat:2024cyq}) analyzed the near-horizon effect of 
the linearized shockwave proposed in \cite{Hawking:2016sgy} as a mechanism for implanting soft supertranslation hair on a Schwarzschild black hole (see also \cite{Choi:2019fuq} for a Wilson line perspective) and showed that its imprint on the horizon is encoded into supertranslation and superrotation charges. In a complementary approach guided by geometric considerations, the authors of \cite{Rahman:2019bmk} defined a black hole memory tensor as the permanent relative displacement of the null geodesic generators of the event horizon. They concluded, however, that it does not appear to be related to the action of horizon supertranslations. An explicit realization of horizon memory sourced by a realistic dynamical process has so far been lacking.

For an encounter of two compact objects, memory at null infinity is induced by the radiation of low-frequency gravitons, which can be emitted either by the massive objects---linear memory \cite{Zeldovich:1974gvh,Braginsky:1987kwo}, which is relevant for scatterings---or by dynamically emitted hard gravitons themselves---nonlinear memory \cite{Christodoulou:1991cr,Thorne:1992sdb,Blanchet:1992br}. In \cite{Cipriani:2026myb}, two of the present authors studied the near-horizon field during a scattering at large impact parameter in the limit of extreme mass ratio. In this regime, full analytic control is possible thanks to black hole perturbation theory techniques \cite{Aminov:2020yma,Bianchi:2021mft,Bautista:2023sdf,Aminov:2023jve} centered on the Teukolsky equation \cite{Teukolsky:1973ha}, which enjoys connections with supersymmetric theories and integrable systems 
\cite{Fioravanti:2023zgi,Fucito:2023afe,Fucito:2024wlg,Cipriani:2025ikx,Fioravanti:2025bts,Cipriani:2026xmx,DiRusso:2026acn}. However, the waveform at the horizon thus obtained does not exhibit any (linear) memory, as its leading nonanalytic behavior for low frequency is
$\omega^2 \log\omega$ \cite{toapCDHH}.

In this Letter, we use the Teukolsky equation to calculate the low-frequency horizon waveform for a merger event. To leading order in the mass ratio, this is modeled by a probe particle moving along a plunging geodesic of the background  Schwarzschild spacetime determined by the heavy object (see \cite{Bini:2026ova,DiRusso:2026fqn,Bini:2026cpw} for recent results on radial infall). We find a nontrivial $1/\omega$ pole and thus a memory at the horizon arising from the near-horizon portion of the trajectory. We then show how this phenomenon can be regarded as a transition induced by electric and magnetic horizon \emph{superrotations}, associated with the light object's energy and angular momentum, plus an angle-independent term associated with the horizon area increase. Moreover, this horizon memory is manifestly superrotation invariant, which neatly matches the fact that horizon superrotations are time-independent, just like supertranslations at null infinity.

\section{Plunging geodesic}
We work on Schwarzschild background,
\begin{equation}\label{eq:backgroundmetric}
	g_{\mu\nu} dx^\mu dx^\nu =  -f(r)\, dv^2 + 2 dv\,dr + r^2\, \gamma_{AB}\,dx^A dx^B
\end{equation}
with $r$ the radial coordinate, $v=t+r_\ast$ the advanced time, $r_\ast = r+2M\log(\tfrac{r}{2M}-1)$ the tortoise coordinate, $x^A=(\theta,\phi)$ the angles and $f(r)=1-\tfrac{2M}{r}$. In our conventions, $M=G\,M_\text{BH}$ with $G$ the Newton constant and $M_\text{BH}$ the physical mass of the black hole.

On this background, we consider a test particle with mass $\mu$ moving along a geodesic $x^\mu(\tau)$ lying on the $\theta=\tfrac{\pi}{2}$ plane, whose energy $E=\mu\sigma$ and angular momentum $L=\mu j$ are given by
\begin{equation}\label{eq:defEL}
    \sigma = f(r)\,\frac{dt}{d\tau}=f(r)\,\frac{dv}{d\tau}-\frac{dr}{d\tau}\,,\qquad
	j=r^2\,\frac{d\phi}{d\tau} \,.
\end{equation}
Choosing $\tau$ to be the proper time affords
\begin{equation}\label{eq:radialequation}
    \left(\frac{dr}{d\tau}\right)^2 = \sigma^2-1-2\left(\frac{j^2}{2r^2}-\frac{M}{r}-\frac{M j^2}{r^3}\right).
\end{equation}

We focus on plunging geodesics, for which $dr/d\tau<0$, and parametrize the geodesic as a function of $r$. It is straightforward to integrate the differential equations \eqref{eq:defEL}, \eqref{eq:radialequation} in the near-horizon limit $r\to2M$. We fix the integration constants  such that the particle reaches the horizon at $v=0$ and $\phi=0$. More general configurations can be obtained by time translation and rotation. Explicitly, to leading order in $r-2M$,
\begin{subequations}\label{eq:nearhorizontrajectory}
\begin{align}
    \tau(r) &= - \frac{1}{\sigma}(r-2M)+\cdots \,,\\
    v(r) &= -\frac{j^2+4 M^2}{8 M^2 \sigma ^2}\,(r-2 M)+\cdots\,,\\
    \phi(r) &=-\frac{j (r-2 M)}{4 M^2 \sigma }+ \cdots 
\end{align}
\end{subequations}
and it is straightforward to go to higher orders.

\section{Newman--Penrose scalars}
We are now interested in the gravitational waves induced on top of the background \eqref{eq:backgroundmetric} by the motion of the probe. So, the dynamical metric reads $\mathsf{g}_{\mu\nu} = g_{\mu\nu} + \delta g_{\mu\nu}$ with a perturbation $\delta g_{\mu\nu}=h_{\mu\nu}$. It is convenient to introduce the background tetrad
\begin{equation}
    \ell =\tfrac{2}{f(r)}\partial_v+\partial_r\,,\ 
    n = - \tfrac{f(r)}{2}\,\partial_r\,,\
    m = \tfrac{1}{\sqrt{2}\,r}\left(
    \partial_\theta + \tfrac{i}{\sin\theta}\,\partial_\phi
    \right)
\end{equation}
and $\bar{m}=m^\ast$, together with the Newman--Penrose scalars
\begin{equation}\label{eq:Psi0Psi4}
    \mathsf{\Psi}_0 \simeq \delta{C}_{\mu\nu\rho\sigma}\,\ell^\mu m^\nu \ell^\rho m^\sigma\,,\quad
    \mathsf{\Psi}_4 \simeq \delta{C}_{\mu\nu\rho\sigma}\,n^\mu \bar m^\nu n^\rho \bar{m}^\sigma\,,
\end{equation}
where $\delta{C}_{\mu\nu\rho\sigma}$ is the Weyl tensor perturbation due to $h_{\mu\nu}$. Eq.~\eqref{eq:Psi0Psi4} is accurate to leading order in the perturbation, or equivalently in the probe mass $\mu$. Moreover, the Newman--Penrose scalars are gauge invariant at linear level, so we need not specify a gauge for $h_{\mu\nu}$ yet.

The linearized Einstein equations
\begin{equation}\label{eq:linearizedEinstein}
    \delta G_{\alpha \beta} = 8\pi G T_{\alpha \beta}\,,
\end{equation}
with 
\begin{equation}\label{eq:stressenergy}
    T^{\alpha\beta} = \frac{\mu}{\sqrt{-g}}\int \delta^{(4)}(x-x(\tau)) \frac{dx^\alpha}{d\tau}\frac{dx^\beta}{d\tau}d\tau
\end{equation}
the stress-energy tensor of the probe, lead to decoupled equations for the variables $\psi=\mathsf{\Psi}_0$ and $\psi=r^4\mathsf{\Psi}_4$, i.e.~the \emph{inhomogeneous} Teukolsky equation for $s=+2$ and $s=-2$ respectively. Introducing the mode decomposition
\begin{equation}\label{eq:modedecomposition}
    \psi = \int \frac{d\omega}{2\pi}\,e^{-i\omega t}
    \sum_{\ell m} Y_{s}^{\ell m}(\theta,\phi)\,R_{\ell m}(\omega, r)\,,
\end{equation}
where $Y_{s}^{\ell m}$ are the spin-weighted spherical harmonics, one can write the retarded solution to the Teukolsky equation for the field \emph{outside} the black hole as follows, letting $\Delta(r)=r(r-2M)$,
\begin{equation}
	\label{eq:retardedsolution}
	\begin{split}
R_{\ell m} &= \frac{\mathfrak{R}_\text{up}(r)}{\mathcal{W}} \int_{2M}^r  \mathfrak{R}_\text{in}(r') \Delta(r')^s T_{\ell m}(r') \,dr'
\\
&+
\frac{\mathfrak{R}_\text{in}(r)}{\mathcal{W}} \int_{r}^\infty  \mathfrak{R}_\text{up}(r') \Delta(r')^s T_{\ell m}(r') \,dr'\,.
	\end{split}
\end{equation}
Here, $T_{\ell m}$ is the source term determined by \eqref{eq:stressenergy} and given in Appendix~\ref{app:source}, while $\mathfrak{R}_\text{in}$ ($\mathfrak{R}_\text{up}$) is a solution of the \emph{homogeneous} Teukolsky equation with purely ingoing (outgoing) boundary conditions at the horizon (at infinity).
For convenience, we fix the normalizations such that 
\begin{equation}\label{eq:defupin}
	\mathfrak{R}_\text{up} = \frac{R^+_H + \mathbb{D}_-^\text{up} R^-_H}{s+4iM\omega}\,,
	\qquad
	\mathfrak{R}_\text{in} = \mathbb{D}_-^\text{in} R_H^-\,,
\end{equation}
where $R^\pm_H$ are outgoing/ingoing solutions at the horizon, 
\begin{equation}\label{eq:R+H-H}
	\begin{split}
	    R^+_H &\sim f(r)^{2iM\omega} e^{i\omega r}(1+\,\dots)\,,\\
	    R^-_H &\sim f(r)^{-s-2iM\omega} e^{-i\omega r}\left(
	1+ c_1 f(r)+ \dots
	\right),
	\end{split}
\end{equation}
up to corrections that are further suppressed as $r\to2M$. In this way, $\mathcal{W}=\Delta(r)^{s+1} \left[\mathfrak{R}_\text{in}\partial_r \mathfrak{R}_\text{up}-\mathfrak{R}_\text{up}\partial_r \mathfrak{R}_\text{in}\right]$, which is independent of $r$, takes the value $\mathcal{W}=(2M)^{2s+1}\mathbb{D}_-^\text{in}$.
Using the techniques developed in \cite{Cipriani:2025ikx,Cipriani:2026myb}, for $s=+2$, we find the following approximate values for the above constants in the low-frequency limit $M\omega\ll1$,
\begin{equation}\label{eq:explicitvaluesDc1}
	\mathbb{D}_-^\text{up} \sim -\frac{8iM\omega}{\ell(\ell^2-1)(\ell+2)} \,,\qquad
	c_1 \sim -\ell^2-\ell-2\,.
\end{equation}
Instead, $\mathbb{D}_-^\text{in}$ drops out from the ratio $\mathfrak{R}_\text{in}/\mathcal{W}$ in \eqref{eq:retardedsolution}.

We are interested in the near-horizon behavior of \eqref{eq:retardedsolution}, for which we need to consider 
\begin{equation}\label{eq:ZHor}
	Z^H_{\ell m,s}= \int_{2M}^\infty \mathfrak{R}_\text{up}(r)\,\Delta(r)^s\, T_{\ell m}(r)\,dr\,.
\end{equation}
Focusing again on the soft limit $M\omega\ll 1$, we  divide the $r$-integration into three parts, and using the methods of \cite{Cipriani:2025ikx,Cipriani:2026myb}, we determine the scaling of the integrand for generic $\ell$ in each region.
In the exterior region, $r> \lambda$ with $2M\ll \lambda \ll \omega^{-1}$, the integrand (times $dr\sim \omega^{-1}$) scales like $\omega^{\ell+1}$.
In the interior region, $2M+\delta r < r < \lambda$,  with $\delta r\ll 2M$, it scales like $\omega$.
The	near-horizon region $2M<r<2M+\delta r$, as we shall see shortly, gives the dominant contribution.\footnote{The dependence on $\delta r$, $\lambda$ cancels between neighboring regions.}
In this last region, we can use \eqref{eq:R+H-H} for the homogeneous solutions and \eqref{eq:nearhorizontrajectory} for the trajectory expanded to second order in $r-2M$. Upon using the analytic continuation\footnote{See \cite{Lo:2025lpo,Srivastava:2021uku} for related regularizations.}
\begin{equation}\label{eq:analyticcontinuation}
	\int_{2M}^{2M+\delta r} \frac{dr}{(r-2M)^{k+1+4iM\omega}} = \frac{(\delta r)^{-k-4iM\omega}}{-k-4iM\omega}\,,
\end{equation}
we observe that the contributions of the type $k=0$, which arise from the ingoing $R_H^-$ branch of $\mathfrak{R}_\text{up}$, give rise to an enhanced $\omega\to0$ scaling. Taking \eqref{eq:explicitvaluesDc1} into account, these terms dominate because they go as $\omega^0$. We can then evaluate \eqref{eq:ZHor} to leading order for  $M\omega\ll1$ by focusing on the near-horizon region. We thus obtain
\begin{equation}\label{eq:Zevenodd}
	\begin{split}
	    Z^{H}_{\ell m, +2} 
        &\sim -E\,(2M)^316 \pi  G  Y_{0}^{\ell m}(\tfrac{\pi}{2},0) \sqrt{\tfrac{(\ell-1)(\ell+2)}{\ell(\ell+1)}} \\
        &
        +L\,(2M)^2\frac{16 i \pi  G  \partial_\theta Y_{0}^{\ell m}(\frac{\pi}{2},0)}{\sqrt{\ell(\ell^2-1)(\ell+2)}}
	\end{split}
\end{equation}
as $\omega\to0$. Note that the first line of \eqref{eq:Zevenodd} contributes for $\ell+m$ even (electric multipoles), while the second line contributes for $\ell+m$ odd (magnetic). The zero-frequency limit \eqref{eq:Zevenodd} is proportional to the energy $E$ and angular momentum $L$ of the probe, and is thus smooth and nonzero in the massless limit $\mu\to0$ (at fixed $E$, $L$).

At this point we can check that \eqref{eq:retardedsolution} is, as expected for the retarded solution, purely ingoing at the horizon and behaves as follows
\begin{equation}\label{eq:toberecovered}
	R_{\ell m} \sim \frac{\mathfrak{R}_\text{in}}{\mathcal{W}}\,Z^H_{\ell m,s}
    \sim \Delta(r)^{-s}\,\frac{e^{-i\omega r_\ast}}{2M}\,Z^H_{\ell m,s}
\end{equation}
as $r\to2M$, with $Z_{\ell m,s}^H$ as in \eqref{eq:ZHor}. Rewriting \eqref{eq:retardedsolution} using \eqref{eq:defupin}, we have 
\begin{align}\label{eq:twolinesR}
	R_{\ell m}(r) 
    &= \frac{\mathfrak{R}_\text{in}(r)}{\mathcal{W}}\,Z^H_{\ell m,s}
	+\frac{\mathbb{D}_-^\text{in}}{\mathcal{W}}
	\int_{2M}^{r}\frac{\Delta(r')^s T_{\ell m}(r')}{s+4iM\omega} 
    \\
    &\times \left[R_H^+(r)R_H^-(r')-R_H^-(r)R_H^+(r')\right] dr'\,.
	\nonumber
\end{align}
Using the asymptotic forms \eqref{eq:R+H-H}, the near-horizon geodesic \eqref{eq:nearhorizontrajectory}, and, for $s=+2$, the analytic continuation \eqref{eq:analyticcontinuation}, we find that the second term on the right-hand side of \eqref{eq:twolinesR} behaves like $f(r)^{-s+1-2iM\omega}$ as $r\to2M$. Therefore, the first term dominates, as it behaves like $f(r)^{-s-2iM\omega}$, and we recover \eqref{eq:toberecovered}. Crucially, we perform this limit before $\omega\to0$.

Using the mode decomposition \eqref{eq:modedecomposition} and the asymptotic behavior \eqref{eq:toberecovered} for $s=+2$, we obtain the near-horizon asymptotics of $\mathsf{\Psi}_0$,
\begin{equation}
    \mathsf{\Psi}_0\sim \frac{\Delta(r)^{-2}}{2M}\int \frac{d\omega}{2\pi}\,e^{-i\omega v}\sum_{\ell m}Y_{+2}^{\ell m}(\theta,\phi)\,Z_{\ell m,+2}^{H}\,,
\end{equation}
and \eqref{eq:Zevenodd} determines the leading soft behavior of $Z_{\ell m,+2}^H$.

\section{Waveform and Memory}
We now specialize to perturbations in Newman--Unti (NU) gauge,
\begin{equation}\label{eq:gaugeNUdef}
    h_{r\mu}=0\,.
\end{equation}
In NU gauge, the radial coordinate $r$ is an affine parameter along the ingoing null geodesics generated by $\partial_r$.
We further impose the horizon boundary conditions 
\begin{equation}\label{eq:horizonfalloffs}
    h_{vv}=0\,,\qquad
    h_{vA}=0\qquad\text{ at }r=2M\,,
\end{equation} 
so that the horizon is locked at $r=2M$.
Indeed, as we shall review, the conditions \eqref{eq:gaugeNUdef} allow for enough residual gauge freedom to always achieve \eqref{eq:horizonfalloffs}. 
We also exclude an exponentially growing behavior as $v\to\infty$.

Any perturbation in NU gauge \eqref{eq:gaugeNUdef} obeying \eqref{eq:horizonfalloffs} is linked to the Newman--Penrose scalar $\mathsf{\Psi}_0$ by the kinematic relation
\begin{equation}\label{eq:identityPsi0NU}
 	\Delta({r})^2\mathsf{\Psi}_0 \sim (2M)^3 (1-4M\partial_v)\partial_v \bar{h}
 \end{equation}
 as $r\to2M$, where $\bar{h}=m^Ah_{AB}m^B$. We decompose $\bar h$ into modes, 
 \begin{equation}\label{eq:modesh}
     \bar{h} 
		\sim 
		\frac{4G}{2M} \int
        \frac{d\omega}{2\pi}\,e^{-i\omega v} \sum_{\ell m}  W^H_{\ell m,+2}(\omega) Y_{+2}^{\ell m}(\theta,\phi)\,
 \end{equation} 
 as $r\to2M$, so that \eqref{eq:identityPsi0NU}
 yields the relation 
 \begin{equation}
	Z^H_{\ell m,+2} = - 4i G\omega (2M)^3 (1+4iM\omega)\,W^H_{\ell m,+2}\,.
 \end{equation}
This in turn determines the leading soft behavior of the ``waveform'' at the horizon, $W_{\ell m,+2}^H$, 
 \begin{equation}
     W_{\ell m,+2}^H \sim \frac{i Z_{\ell m,+2}^H}{4G\omega(2M)^3}\,,
 \end{equation}
 with $Z^H_{\ell m,+2}$ given by \eqref{eq:Zevenodd}.
The opposite helicity $h=\bar{m}^Ah_{AB}\bar{m}^B$ is decomposed into the modes as in \eqref{eq:modesh}, but with $W^{H}_{\ell m,-2}$ and $Y_{-2}^{\ell m}$. Recall that $W^{H}_{\ell m,-|s|}=(-1)^{\ell+m+s}W_{\ell m,+|s|}^H$ by parity.
Performing the mode sum and using\footnote{Indices on the sphere are always raised and lowered with $\gamma_{AB}$ and its inverse, except for $m_A=g_{AB}\,m^B$ with $g_{AB}=r^2 \gamma_{AB}$.} $h^\text{TT}_{AB}=m_A m_B \,h+\bar m_A \bar m_B \bar h$, we can thus reconstruct the change in the traceless part of the angular metric at the horizon.
Letting $D_A$ denote the covariant derivative on the sphere compatible with the round metric $\gamma_{AB}$ and $\epsilon_{AB}$ the associated volume form (with the convention $\epsilon_{\theta\phi}=+\sin\theta$), 
we find the following result 
\begin{equation}\label{eq:TTmemoryNU}
    \Delta h_{AB}^\text{TT}=D^{\phantom{m}}_{A}Y_{B}+D^{\phantom{m}}_{B}Y_{A}-\gamma_{AB}D\cdot Y
\end{equation}
with $Y_{A}=D_A y+\epsilon\indices{_A^B}D_Bz$ and 
\begin{equation}\label{eq:ymzm}
    \begin{split}
        y&=8GME\log(1-\hat{x}\cdot \hat{n})\,,\\
        z&=-2G(\vec{L}\cdot \hat{n})\log(1-\hat{x}\cdot \hat{n})\,.
    \end{split}
\end{equation}
Here we introduced $\hat x=(1,0,0)$, labeling the point where the particle enters the horizon, and $\vec{L}=(0,0,L)$ the angular momentum vector of the probe in Cartesian components, while $\hat n=(\sin\theta\cos\phi,\sin\theta\sin\phi,\cos\theta)$. 
By a similar derivation for $s=+1$, we also recover the recent result \cite{Feleppa:2026inb} for the electromagnetic field of a plunging charged probe (see Appendix~\ref{app:EM}).

To determine $\gamma^{AB}h_{AB}$, we can employ instead the $vv$ component of the equations of motion \eqref{eq:linearizedEinstein}, which at $r=2M$ reads
\begin{equation}\label{eq:NullRaych}
    (1-4M\partial_v)\gamma^{AB}\partial_v h_{AB}  =  256\pi G M^3 T_{vv}.
\end{equation}
Here,
\begin{equation}\label{eq:Tvvat2M}
	T_{vv}\big|_{r=2M} = \frac{E}{(2M)^2}\,\delta(v)\,\delta^{(2)}(\hat x,\hat n)\, ,
\end{equation}
with $\delta^{(2)}(\hat{x},\hat{n})$ the invariant $\delta$ function on the unit two-sphere. Imposing teleological boundary conditions to discard an exponentially growing solution as $v\to\infty$, Eq.~\eqref{eq:NullRaych} yields
\begin{equation}\label{TraceSolution}
\begin{split}
     \gamma^{AB}h_{AB} = 64\pi GM E  \delta^{(2)}(\hat x,\hat n) [\theta(-v)e^{\tfrac{v}{4M}} +\theta(v)]
    \end{split}
\end{equation}
at $r=2M$.
This immediately gives the change
\begin{equation}\label{eq:TRACEmemoryNU}
    \gamma^{AB}\Delta h_{AB}  =  64\pi G ME\,\delta^{(2)}(\hat x,\hat n)\,.
\end{equation}
Recalling that $h_{AB}=h^\text{TT}_{AB}+\tfrac{1}{2}\,\gamma_{AB}\left(\gamma^{CD}h_{CD}\right)$ and using
\begin{equation}
	D\cdot Y = 32\pi G M E \,\delta^{(2)}(\hat x,\hat n)-8GME\,,
\end{equation}
where we employed $D^2 \log(1-\hat{x}\cdot\hat{n})=4\pi\delta^{(2)}(\hat x,\hat n)-1$ (with $D^2=D^A D_A$), we can combine \eqref{eq:TTmemoryNU} and \eqref{eq:TRACEmemoryNU} to obtain the change in the full angular metric
\begin{equation}\label{eq:memoryNU}
	\Delta h_{AB} = 8GME\,\gamma_{AB} + D_AY_B + D_BY_A\,.
\end{equation}

Eq.~\eqref{eq:memoryNU} is our main result and constitutes a concrete dynamical example of the black hole memory tensor $\Delta_{AB}=\tfrac{1}{2}\Delta h_{AB}$ first introduced by \cite{Rahman:2019bmk} based on geometric considerations. For a probe falling into the horizon, the effect is completely determined by the probe's energy and angular momentum, and by the point of entry, via \eqref{eq:ymzm}. It is thus universal in the sense that it does not depend on any details of the trajectory far from the black hole. Subleading soft terms provide the black hole tidal response \cite{Poisson:2009qj} to the distant particle in the far past (and far future in the case of scattering) \cite{toapCDHH}.

The first term on the right-hand side of \eqref{eq:memoryNU} captures the increase in the horizon area, $A=\int \sqrt{\text{det}(\mathsf{g}_{AB})}\,d\theta\,d\phi$, which is given by 
\begin{equation} \label{eq:area increase}
	\Delta A=\tfrac{1}{2}\int \gamma^{AB}\Delta h_{AB}\, d\Omega\,=4\pi (8 G M E)\,,
\end{equation}
with $d\Omega = \sqrt{\text{det}(\gamma_{AB})}\,d\theta\,d\phi$.
Therefore, it drops out considering the area-rescaled metric
\begin{equation}\label{eq:memoryNUrescaled}
	\Delta \left[(16\pi M^2)\mathsf{g}_{AB}/A\right] = D_AY_B + D_BY_A\,.
\end{equation}
The remaining terms in \eqref{eq:memoryNU} can be instead interpreted as a horizon superrotation, as we now explain. 

\section{Memory from Horizon Superrotations}
Let us now relate the horizon memory effect to the action of infinite-dimensional symmetries on the horizon geometric data.
The most general diffeomorphism preserving the NU gauge conditions \eqref{eq:gaugeNUdef} is generated by 
\begin{equation}\label{eq:gaugeNU}
\begin{split}
    \chi&= \mathcal T(v,x^A)\partial_v + \Big(\mathcal Y^A(v,x^B)-\frac{f}{2M}\,D^A\mathcal T\Big)\partial_A \\
    &+\l(\mathcal X(v,x^A)-r f \partial_v \mathcal T\r)\partial_r\,,
\end{split}
\end{equation}
where $\mathcal T(v,x^A)$, $\mathcal Y^A(v,x^B)$, $\mathcal X(v,x^A)$ are arbitrary functions \cite{Donnay:2015abr,Donnay:2016ejv}.  The near-horizon boundary conditions  \eqref{eq:horizonfalloffs} and the requirement that perturbations do not grow exponentially as $v \to \infty$ restrict the symmetry parameters to
\begin{equation}\label{eq:residualNU}
   \mathcal X=0, \qquad \partial_v\mathcal Y^A =0\,.
\end{equation}
The first condition ensures that residual transformations are tangent to the horizon (since $\chi^r|_{r=2M}=0$). In other words, the freedom encoded in $\mathcal X(v,x^A)$ can be used to lock the horizon at the position $r=2M$. 
The residual symmetries \eqref{eq:gaugeNU} with \eqref{eq:residualNU} are thus parametrized by horizon supertranslations $\mathcal T(v,x^A)$ and superrotations $\mathcal Y^A(x^B)$, which obey the algebra 
$ \big[\chi(\mathcal T_1,\mathcal Y_1),\,\chi(\mathcal T_2,\mathcal Y_2)\big] = \chi(\mathcal T_{12},\mathcal Y_{12})$
with $\;\mathcal T_{12} =\mathcal T_1\,\partial_v \mathcal T_2  + \mathcal Y_1^A\partial_A\mathcal T_2 - (1 \leftrightarrow 2)$, $\mathcal Y_{12}^A = \mathcal Y_1^B\partial_B \mathcal Y_2^A - (1 \leftrightarrow 2)$ \cite{Donnay:2016ejv}.

On the horizon, these residual symmetries act as 
\begin{equation} \label{eq: action of superrotations}
    \delta_\chi h_{AB}|_{r=2M}= (2M)^2 (D_A \mathcal Y_B+D_B \mathcal Y_A)\,,
\end{equation}
while leaving the other components unchanged. Thus, superrotations induce a \emph{shift} of the angular part of the horizon metric, whereas supertranslations act trivially at the horizon. Comparing \eqref{eq: action of superrotations} with \eqref{eq:memoryNU}, we thus see that, up to an angle-independent term associated with the area increase, the horizon memory can be understood as a transition between an early and late time induced by a superrotation of the form $\mathcal Y_A=\frac{1}{(2M)^2}\,Y_A$, with $Y_A$ including an electric part governed by the probe's energy and a magnetic part governed by its angular momentum as in \eqref{eq:ymzm}. This provides a horizon analog of the relation between gravitational memory and supertranslations at infinity \cite{Ashtekar:2014zsa,Strominger:2014pwa}.

\section{Comparison with Bondi Gauge}
While the horizon memory tensor defined geometrically $\Delta_{AB}$ is gauge-invariant, it is useful to review the discussion in Bondi gauge, as adopted in \cite{Cipriani:2026myb}, and compare with the NU expressions obtained previously.
In Bondi gauge,
\begin{equation}\label{eq:gaugeBondidef}
    h_{rr}=0\,,\qquad h_{rA}=0\,,\qquad \gamma^{AB}h_{AB}=0\,,
\end{equation}
the radius $r$ is an areal coordinate (spheres of radius $r$ have area $4\pi r^2$ also in the perturbed spacetime). However, the conditions \eqref{eq:gaugeBondidef} only allow for enough residual gauge freedom to fix
\begin{equation}\label{eq:horizonfalloffsBondi}
    h_{vA}=0\qquad \text{ at }r=2M\,,
\end{equation}
while in general $h_{vv}$ does not vanish at $r=2M$ (see \eqref{eq:hvvconstraint} below). We also impose that perturbations vanish as $v\to-\infty$.

As a result, the relation between $\mathsf{\Psi}_0$ and $h_{AB}$ acquires an extra term involving $h_{vv}$, compared to \eqref{eq:identityPsi0NU},
\begin{equation}\label{eq:identityPsi0Bondi}
	\begin{split}
	    \Delta(r)^2\mathsf{\Psi}_0 
        &\sim (2M)^3 [(1-4M\partial_v)\partial_v \bar{h}
        \\
        &-4M m^A m^B D_A D_B h_{vv} ]
	\end{split}
\end{equation}
as $r\to2M$, and the memory tensor is now given by
$\Delta_{AB} = \tfrac{1}{2}\,\Delta h_{AB}-2M \int dv \,D_A D_Bh_{vv} + (2M)^2 \gamma_{AB} \Delta h_{vv}$ evaluated at $r=2M$.

To determine $h_{vv}$, we can resort again to the $vv$ component of the equations of motion \eqref{eq:linearizedEinstein}. In this gauge, it takes the form\footnote{Eq.~\eqref{eq:hvvconstraint} affords the exact solution $$h_{vv} = \theta(v)
	\protect\frac{GE}{M} \protect\sum_{\ell} (2\ell+1)P_\ell(\protect\hat x\cdot \protect\hat n)
	 e^{-\frac{v}{4M}\ell(\ell+1)}$$ at $r=2M$,
in terms of the Legendre polynomials $P_\ell$.}
\begin{equation}\label{eq:hvvconstraint}
	4M\partial_v h_{vv} - D^2 h_{vv} = 64\pi GM^2 T_{vv}
\end{equation}
at $r=2M$, with $T_{vv}|_{r=2M}$ given by \eqref{eq:Tvvat2M}. Combining \eqref{eq:identityPsi0Bondi}, \eqref{eq:Zevenodd} and the solution of \eqref{eq:hvvconstraint}, we find that in this gauge $\Delta h_{AB}$ only contains the magnetic memory,
\begin{equation}\label{eq:memoryBondi}
	\Delta h_{AB} = D_A\tilde{Y}_B + D_B\tilde{Y}_A\,,
\end{equation}
with $\tilde Y_A = \epsilon_{AB}D^B z$ and $z$ as in \eqref{eq:ymzm}.
As a cross-check, we also derived \eqref{eq:memoryBondi} in a technically independent way through the $s=-2$ Teukolsky equation \cite{toapCDHH}. 

The residual symmetries $\xi$ of \eqref{eq:gaugeBondidef}, \eqref{eq:horizonfalloffsBondi} are given by
\begin{equation}\label{eq:xiBondi}
    \xi = \mathcal T(v,x^A)\,\partial_v
    + \Big(\tilde{\mathcal{Y}}^A(x^B) - \frac{f}{2M}\,D^A \mathcal T\Big)\partial_A
+ \frac{rf}{4M}\,D^2\mathcal T\,\partial_r
\end{equation}
with supertranslations $\mathcal T(v,x^A)$ and \emph{magnetic} superrotations $\tilde{\mathcal{Y}}_A=\epsilon_{AB}D^B \tilde{z}$, where $\tilde{z}=\tilde{z}(x^A)$ is time-independent.
Their action on the angular components of the metric on the horizon reads
\begin{equation}
    \delta_{\xi}h_{AB}|_{r=2M} = (2M)^2(D_A\tilde{\mathcal{Y}}_B+D_B \tilde{\mathcal{Y}}_A)\,,
\end{equation}
which coincides with the magnetic memory \eqref{eq:memoryBondi} for $\tilde{\mathcal{Y}}_A = \tfrac{1}{(2M)^2}\,\tilde{Y}_A$. We thus see that, in Bondi gauge, only the magnetic part of the memory at the horizon
can be naturally interpreted as the action of a horizon superrotation. Its electric and trace parts are encoded in $h_{vv}|_{r=2M}$, which is invariant under the residual symmetries \eqref{eq:xiBondi}.

The comparison between the two gauges also clarifies why the memory tensor takes its simplest form in NU gauge. The conditions \eqref{eq:gaugeNUdef}, \eqref{eq:horizonfalloffs} define Gaussian null coordinates which, as noted in \cite{Rahman:2019bmk}, are well suited to define a memory tensor at the horizon, since $x^A$ are comoving with the horizon and thus label the same horizon generator at early and late times. Instead, in Bondi gauge, the horizon is shifted to $r=2M + \delta r_H$ and $\frac{dx^A}{dv}=-\frac{1}{(2M)^2} D^A \delta r_H$, which is 
why the memory tensor differs from $\frac{1}{2}\Delta h_{AB}$ by an electric (and trace) term.

\section{Charges and Balance Law}
As in \cite{Donnay:2015abr,Donnay:2016ejv}, we use the covariant formalism \cite{Barnich:2001jy} applied to the horizon to derive the charges associated with a residual symmetry $\chi$,
$\delta Q_\chi[g,h]
=
\oint
k_\chi[g,h]\,$,
with $k_\chi[g,h]$ a spacetime two-form whose explicit expression for Einstein gravity can be found in the aforementioned works.
The surface charge is the integral over a cross-section of the horizon at fixed $v$ and, focusing on magnetic superrotations, we find, at $r=2M$,
 \begin{equation}
 	Q_{\tilde{\mathcal Y}} = \frac{(2M)^2}{16\pi G}\,\int d\Omega  \,\tilde{\mathcal Y}^A
 	\,\partial_r h_{vA} \,,
 \end{equation}
and this expression is valid in either NU or Bondi gauge.
By the equations of motion, it satisfies the balance law
 \begin{equation}\label{eq:balanceY}
 	\partial_v Q_{\tilde{\mathcal Y}} = \int d\Omega\, \tilde{\mathcal  Y}^A \left[
 	-
 	(2M)^2 T_{vA}
 	+
 	\frac{\partial_v D^B h_{AB}}{16\pi G}
 	\right].
 \end{equation}
The writing \eqref{eq:balanceY} clearly identifies a hard part, due to the matter stress-energy tensor, and a soft part, involving the $v$-derivative of the gravitational field.

Let us now consider the specific solution discussed above, for which the memory reads \eqref{eq:memoryNU} and for which 
\begin{equation}\label{eq:TvAat2M}
    T_{vA}\big|_{r=2M} = - \frac{(\vec{L}\times \hat n)\cdot \partial_A\hat n}{(2M)^2}\,\delta(v)\,\delta^{(2)}(\hat{x},\hat{n})\,.
\end{equation}
Then, for $\tilde{z}$ with $\ell\ge2$ modes, the integral $\int dv$ of the right-hand side of \eqref{eq:balanceY} vanishes, revealing that the magnetic memory is equivalent to the balance between soft and hard magnetic superrotation charges at the horizon,
\begin{equation}\label{eq:hardsoftmagneticbalance}
\int d\Omega\, D^A\tilde{\mathcal{Y}}^B \Delta h_{AB} = - 16\pi G(2M)^2 \int d\Omega\,dv\,\tilde{\mathcal{Y}}^AT_{vA}\,.
\end{equation}
Conversely, one could use the equations of motion \eqref{eq:linearizedEinstein} to independently derive $\Delta \partial_r h_{vA}=0$ at $r=2M$ for $\ell\ge2$ modes and use \eqref{eq:hardsoftmagneticbalance} to \emph{derive} the magnetic memory \eqref{eq:memoryBondi}.

Instead, for the $\ell=1$ modes of $\tilde{z}$, the last term in \eqref{eq:balanceY} vanishes, and we recover the conservation of angular momentum. Choosing $\tilde{z}=\hat{L}\cdot \hat{n}$ with $\hat{L}=\vec{L}/L$, so $\tilde{\mathcal{Y}}_A = (\hat{L}\times \hat{n})\cdot \partial_A \hat{n}$,  and using \eqref{eq:TvAat2M}, we obtain the increase in the black hole angular momentum induced by the absorption of the probe particle, $\Delta Q_{\tilde{\mathcal{Y}}} =  L$.
Let us also mention that the charge for time translations obeys, using \eqref{eq:area increase}, $\Delta Q_{\partial_v} = \frac{\kappa}{2\pi}\frac{\Delta A}{4 G}=E$, with $\kappa=\frac{1}{4M}$ the background surface gravity, consistently with the first law of black hole thermodynamics.

\section{Discussion}
In this Letter, we obtained for the first time an explicit incarnation of the black hole memory effect \cite{Rahman:2019bmk} for a realistic dynamical process, i.e.~a gravitational binary merger in the extreme mass ratio, which is one of the targets of LISA. We have also shown how this effect is a manifestation of the underlying near-horizon superrotation symmetries. This opens several new avenues for future investigation. On the formal side, a natural objective is to further analyze the implications of near-horizon asymptotic symmetries and their Ward identities, starting from soft theorems for the $S$-matrix on Schwarzschild background \cite{tHooft:1996rdg,Gaddam:2020rxb,Adamo:2021rfq, Aggarwal:2023qwl,Mao:2023dsy}. On the observational side, it will be interesting to explore prospects for (gedanken?) experiments to measure the horizon memory effect derived here. Additionally, the smoothness of the effect in the massless limit suggests that an analogous phenomenon ought to arise at nonlinear order in the perturbation due to the ingoing flux of gravitational waves into the horizon, an analog of the nonlinear memory effect. Nonlinear memory at the horizon can be expected to be relevant for processes where the compact objects remain away from each other, such as scatterings or bound systems in the post-Newtonian regime, and could be investigated in a perturbative multi-scale approach \cite{Seraj:2026iwu}.

\begin{acknowledgments}
We thank Rodolfo Russo and Ali Seraj for useful discussions. We acknowledge the use of Claude Opus 5.5 for speeding up computations and proofreading. The paper was written by the authors, and all computations were independently checked by them; the authors take full responsibility for its content. A.C. acknowledges support from the Deutsche Forschungsgemeinschaft (DFG) project “GROOVHY” (BE 6301/5-1 Projektnummer: 523180871). L.D. is a Research Associate of the Fonds de la Recherche Scientifique – FNRS. She is supported by the European Research Council (ERC) Project 101076737 -- CeleBH. Views and opinions expressed are however those of the authors only and do not necessarily reflect those of the European Union or the European Research Council. Neither the European Union nor the granting authority can be held responsible for them. L.H. gratefully acknowledges the warm hospitality and the financial support extended to him by the IPhT during the final stages of this project.
\end{acknowledgments}

\appendix 

\section{The source term}
\label{app:source}
The source $T_{\ell m}$ appearing in \eqref{eq:retardedsolution} is determined by the probe's trajectory $x^\mu(\tau)$. We focus on a geodesic lying on the $\theta=\frac{\pi}{2}$ plane. For a trajectory such that $\dot r \neq 0$, such as a plunge ($\dot r<0)$, it takes the following form,
\begin{equation}\label{eq:sourceTlm}
	T_{\ell m}=\sum_{i=0}^{|s|}b^i_{\ell m}\,\mathcal M_i\Big[r^{-2}\epsilon^s\left|\tfrac{d\tau}{dr}\right|^{1-|s|}e^{i\omega t(r)-im\phi(r)}\Big]\,,
\end{equation}
with $\epsilon=-\text{sign}(\dot r)$. For more general trajectories, such as  scatterings, one must sum \eqref{eq:sourceTlm} over the branches where $\dot r$ has definite sign.

The $b^i_{\ell m}$ coefficients are given, for $|s|=2$, by
\begin{equation}
    \begin{split}
        b^0_{\ell m}&=\pi\sqrt{\ell(\ell^2-1)(\ell+2)}\,Y_{0}^{\ell m}(\tfrac{\pi}{2},0)\,,\\
        b^1_{\ell m}&=2\pi\sqrt{(\ell-1)(\ell+2)}\,Y_{s/|s|}^{\ell m}(\tfrac{\pi}{2},0)\,,\\
        b^2_{\ell m}&=2\pi\,Y_{s}^{\ell m}(\tfrac{\pi}{2},0)\,,
    \end{split}
\end{equation}
for $|s|=1$, by
\begin{equation}
	\begin{split}
	    b^0_{\ell m}&=4\pi\sqrt{\ell(\ell+1)}\,Y^{\ell m}_0(\tfrac{\pi}{2},0)\,,
        \\
        b^1_{\ell m}&=4\pi\,Y^{\ell m}_s(\tfrac{\pi}{2},0)\,,
	\end{split}
\end{equation}
and, for $s=0$, by $b^0_{\ell m}=4\pi Y_0^{\ell m}(\frac{\pi}{2},0)$.

We denote derivatives with respect to $r$ with a prime, e.g.~$\ell\cdot x'= \ell_\mu \tfrac{dx^\mu}{dr}$, and introduce the operators $\tilde{J}^{(a)}_{\pm}=\partial_r\pm\frac{i\omega}{f(r)}+\frac{a}{r}$, which act on everything to their right.
The $\mathcal{M}_i$ operators are then given, for $s=+2$, by
\begin{equation}
   \begin{split}
        \mathcal{M}_0[\cdot]&=4G\mu (\ell \cdot x')^2 [\cdot]\,,\\
        \mathcal{M}_1[\cdot]&=4\sqrt{2}\,G\mu r
        \tilde{J}^{(+3)}_-
        (\ell \cdot x')(m\cdot x') [\cdot]\,,\\
        \mathcal{M}_2[\cdot]&=4G\mu r^2\tilde{J}^{(+5)}_-\tilde{J}^{(+1)}_-(m \cdot x')^2 [\cdot]\,,
   \end{split}
\end{equation}
for $s=-2$, by
\begin{equation}
   \begin{split}
        \mathcal{M}_0[\cdot]&= 4G\mu r^4(n \cdot x')^2 [\cdot]\,,\\
        \mathcal{M}_1[\cdot]&=2\sqrt{2}\,G\mu r^3 f^2
        \tilde{J}^{(+1)}_+ \tfrac{r^2}{f}
        (n \cdot x')(\bar{m}\cdot x') [\cdot]\,,\\
        \mathcal{M}_2[\cdot]&=G\mu r f^2 \tilde{J}^{(0)}_+r^4\tilde{J}^{(0)}_+ r (\bar{m} \cdot x')^2 [\cdot]\,,
   \end{split}
\end{equation}
for $s=+1$, by
\begin{equation}
\mathcal M_0=\frac{q_e\,r}{\sqrt2}\,(\ell\cdot x')\,,\quad\mathcal M_1=q_e\,r^2\,\tilde J^{(3)}_-\,(m\cdot x')\,,\label{eq:Mp1}
\end{equation}
for $s=-1$,
\begin{equation}
	\mathcal{M}_0=\frac{q_e\,r^3}{\sqrt2}\,(n\cdot x')\,,\quad\mathcal M_1=\frac{q_efr^2}2\,\tilde J^{(1)}_+\,r^2\,(\bar m\cdot x')\,,\label{eq:Mm1}
\end{equation}
and, for $s=0$, by $\mathcal{M}_0=-q r^2$.

We included for completeness as $s=0$ the case of the Klein--Gordon equation,
\begin{equation}\label{eq:KleinGordon}
    \Box \varphi=-4\pi \rho\,,\quad
    \rho = \frac{q}{\sqrt{-g}}\int \delta^{(4)}(x-x(\tau))\,d\tau\,,
\end{equation}
for which the ``master'' variable is simply $\psi=\varphi$.

\section{Electromagnetic Memory}
\label{app:EM}

We can derive an electromagnetic analog of the memory effect described in the text.
For a particle with electric charge $q_e$, the Teukolsky approach to solve the Maxwell equations, 
\begin{equation}\label{eq:Maxwell}
    \nabla_\mu F^{\mu\nu}=-4\pi J^\nu
\end{equation}
with
\begin{equation}
    J^\mu = \frac{q_e}{\sqrt{-g}}\int \delta^{(4)}(x-x(\tau))\,\frac{dx^\mu}{d\tau}\,d\tau\,,
\end{equation}
applies with $\psi=\mathsf{\Phi}_0$, corresponding to $s=+1$, and $\psi=r^2 \mathsf{\Phi}_2$, for $s=-1$, in terms of the Newman--Penrose scalars
\begin{equation}
	\mathsf{\Phi}_0=\ell^\mu F_{\mu\nu} m^\nu\,,\qquad
	\mathsf{\Phi}_2=\bar{m}^\mu F_{\mu\nu} n^\nu\,.
\end{equation} 
The retarded solution is \eqref{eq:retardedsolution} with the source term in Appendix~\ref{app:source}.
Using the analytic continuation \eqref{eq:analyticcontinuation} and the low-frequency value
$\mathbb{D}_-^\text{up} \sim \frac{4iM\omega}{\ell(\ell+1)}$  for $s=+1$ (in this case, the coefficient $c_1$ appearing in \eqref{eq:R+H-H} is not needed),
we get
\begin{equation}\label{eq:ZEM}
	Z_{\ell m,+1}^H \sim - \frac{16\sqrt{2}\,M^2\pi q_e}{\sqrt{\ell(\ell+1)}}\,Y_0^{\ell m}(\tfrac{\pi}{2},0)\,.
\end{equation}
This vanishes for odd $\ell+m$, so it has no magnetic part.
Connecting $\mathsf{\Phi}_0$ to the gauge field $A_\mu$ in a gauge obeying $A_v=0$ at $r=2M$ via the kinematic relation
$
\Delta(r)\mathsf{\Phi}_0\sim 2(2M)^2\partial_v \bar{A}
$
with $\bar{A}=m^\mu A_\mu$, which holds as $r\to2M$, we obtain the purely electric memory effect
\begin{equation}
	\Delta A_A = -q_e D_A \log(1-\hat{x}\cdot \hat{n})\,.
\end{equation}
Since $\Delta A_A=\int F_{vA}\,dv$, we thus find agreement with the recent result \cite{Feleppa:2026inb} (taking $q=4\pi q_e$ into account).

The scalar case $s=0$ follows a different pattern from the $s=1,2$ ones studied above. When calculating $Z_{\ell m,0}^H$, the near-horizon contribution vanishes in the limit $\delta r \to 0$, the interior region goes like $\omega^0$, while the exterior one goes like $\omega^\ell$ for $\ell \geq 1$ and like $\log \omega$ for $\ell=0$. This logarithm  dominates the scalar profile for low frequencies.

\bibliographystyle{utphys} 
\bibliography{references}

@article{Adamo:2021rfq,
    author = "Adamo, Tim and Cristofoli, Andrea and Tourkine, Piotr",
    title = "{Eikonal amplitudes from curved backgrounds}",
    eprint = "2112.09113",
    archivePrefix = "arXiv",
    primaryClass = "hep-th",
    doi = "10.21468/SciPostPhys.13.2.032",
    journal = "SciPost Phys.",
    volume = "13",
    number = "2",
    pages = "032",
    year = "2022"
}

@article{Bini:2026cpw,
    author = "Bini, Donato and Di Russo, Giorgio",
    title = "{Analytic self-force effects on radial infalling particles in the Schwarzschild spacetime: The radiated energy}",
    eprint = "2601.11186",
    archivePrefix = "arXiv",
    primaryClass = "gr-qc",
    doi = "10.1103/cxhl-vj76",
    journal = "Phys. Rev. D",
    volume = "113",
    number = "10",
    pages = "104069",
    year = "2026"
}

@article{tHooft:1996rdg,
    author = "'t Hooft, Gerard",
    title = "{The Scattering matrix approach for the quantum black hole: An Overview}",
    eprint = "gr-qc/9607022",
    archivePrefix = "arXiv",
    reportNumber = "THU-96-26",
    doi = "10.1142/S0217751X96002145",
    journal = "Int. J. Mod. Phys. A",
    volume = "11",
    pages = "4623--4688",
    year = "1996"
}

@article{Aggarwal:2023qwl,
    author = "Aggarwal, Ankit and Gaddam, Nava",
    title = "{All near-horizon symmetries of the Schwarzschild black hole in linearised gravity}",
    eprint = "2309.05775",
    archivePrefix = "arXiv",
    primaryClass = "hep-th",
    doi = "10.1007/JHEP01(2025)031",
    journal = "JHEP",
    volume = "01",
    pages = "031",
    year = "2025"
}

@article{Mao:2023dsy,
    author = "Mao, Pujian and Zhang, Kai-Yu and Zhou, Bochen",
    title = "{Near horizon linearized gravity and soft theorem}",
    eprint = "2311.03773",
    archivePrefix = "arXiv",
    primaryClass = "hep-th",
    doi = "10.1103/PhysRevD.109.065022",
    journal = "Phys. Rev. D",
    volume = "109",
    number = "6",
    pages = "065022",
    year = "2024"
}

@article{Barnich:2001jy,
    author = "Barnich, Glenn and Brandt, Friedemann",
    title = "{Covariant theory of asymptotic symmetries, conservation laws and central charges}",
    eprint = "hep-th/0111246",
    archivePrefix = "arXiv",
    reportNumber = "ULB-TH-01-19, MPI-MIS-94-2001",
    doi = "10.1016/S0550-3213(02)00251-1",
    journal = "Nucl. Phys. B",
    volume = "633",
    pages = "3--82",
    year = "2002"
}

@article{Teukolsky:1973ha,
    author = "Teukolsky, Saul A.",
    title = "{Perturbations of a rotating black hole. 1. Fundamental equations for gravitational electromagnetic and neutrino field perturbations}",
    doi = "10.1086/152444",
    journal = "Astrophys. J.",
    volume = "185",
    pages = "635--647",
    year = "1973"
}

@article{DiRusso:2026acn,
    author = "Di Russo, Giorgio and Fioravanti, Davide and Olivi, Francesco and Rossi, Marco",
    title = {{Scalar perturbations in extremal Reissner-Nordstr{\"o}m geometry: new methods at work}},
    eprint = "2611.33123",
    archivePrefix = "arXiv",
    primaryClass = "hep-th",
    month = "11",
    year = "2026"
}

@article{Thorne:1992sdb,
    author = "Thorne, Kip S.",
    title = "{Gravitational-wave bursts with memory: The Christodoulou effect}",
    doi = "10.1103/PhysRevD.45.520",
    journal = "Phys. Rev. D",
    volume = "45",
    number = "2",
    pages = "520--524",
    year = "1992"
}

@article{Cipriani:2026xmx,
    author = "Cipriani, Andrea and Nagar, Alessandro and Fucito, Francesco and Morales, Jos{\'e} Francisco",
    title = "{From the confluent Heun equation to a new factorized and resummed gravitational waveform for circularized, nonspinning, compact binaries}",
    eprint = "2602.08833",
    archivePrefix = "arXiv",
    primaryClass = "gr-qc",
    doi = "10.1103/s4tk-z574",
    journal = "Phys. Rev. D",
    volume = "114",
    number = "2",
    pages = "024015",
    year = "2026"
}

@article{Fucito:2023afe,
    author = "Fucito, Francesco and Morales, Jose Francisco",
    title = "{Post Newtonian emission of gravitational waves from binary systems: a gauge theory perspective}",
    eprint = "2311.14637",
    archivePrefix = "arXiv",
    primaryClass = "gr-qc",
    doi = "10.1007/JHEP03(2024)106",
    journal = "JHEP",
    volume = "03",
    pages = "106",
    year = "2024"
}

@article{Aminov:2023jve,
    author = "Aminov, Gleb and Arnaudo, Paolo and Bonelli, Giulio and Grassi, Alba and Tanzini, Alessandro",
    title = "{Black hole perturbation theory and multiple polylogarithms}",
    eprint = "2307.10141",
    archivePrefix = "arXiv",
    primaryClass = "hep-th",
    reportNumber = "CERN-TH-2023-110",
    doi = "10.1007/JHEP11(2023)059",
    journal = "JHEP",
    volume = "11",
    pages = "059",
    year = "2023"
}

@article{Bautista:2023sdf,
    author = "Bautista, Yilber Fabian and Bonelli, Giulio and Iossa, Cristoforo and Tanzini, Alessandro and Zhou, Zihan",
    title = "{Black hole perturbation theory meets CFT2: Kerr-Compton amplitudes from Nekrasov-Shatashvili functions}",
    eprint = "2312.05965",
    archivePrefix = "arXiv",
    primaryClass = "hep-th",
    doi = "10.1103/PhysRevD.109.084071",
    journal = "Phys. Rev. D",
    volume = "109",
    number = "8",
    pages = "084071",
    year = "2024"
}

@article{Bianchi:2021mft,
    author = "Bianchi, Massimo and Consoli, Dario and Grillo, Alfredo and Morales, Jose Francisco",
    title = "{More on the SW-QNM correspondence}",
    eprint = "2109.09804",
    archivePrefix = "arXiv",
    primaryClass = "hep-th",
    doi = "10.1007/JHEP01(2022)024",
    journal = "JHEP",
    volume = "01",
    pages = "024",
    year = "2022"
}

@article{Aminov:2020yma,
    author = "Aminov, Gleb and Grassi, Alba and Hatsuda, Yasuyuki",
    title = "{Black Hole Quasinormal Modes and Seiberg{\textendash}Witten Theory}",
    eprint = "2006.06111",
    archivePrefix = "arXiv",
    primaryClass = "hep-th",
    reportNumber = "RUP-20-18",
    doi = "10.1007/s00023-021-01137-x",
    journal = "Annales Henri Poincare",
    volume = "23",
    number = "6",
    pages = "1951--1977",
    year = "2022"
}

@article{LISA:2022kgy,
    author = "Arun, K. G. and others",
    collaboration = "LISA",
    title = "{New horizons for fundamental physics with LISA}",
    eprint = "2205.01597",
    archivePrefix = "arXiv",
    primaryClass = "gr-qc",
    doi = "10.1007/s41114-022-00036-9",
    journal = "Living Rev. Rel.",
    volume = "25",
    number = "1",
    pages = "4",
    year = "2022"
}

@article{DiRusso:2026fqn,
    author = "Di Russo, Giorgio and Bini, Donato",
    title = "{Gravitational waveform from radial infall at the third-and-half post-Newtonian order}",
    eprint = "2605.08798",
    archivePrefix = "arXiv",
    primaryClass = "gr-qc",
    doi = "10.1103/4l7c-9hr7",
    journal = "Phys. Rev. D",
    volume = "114",
    number = "6",
    pages = "064069",
    year = "2026"
}

@article{Bini:2026ova,
    author = "Bini, Donato and Di Russo, Giorgio",
    title = "{Radial fall: The gravitational waveform up to the second-and-half post-Newtonian order}",
    eprint = "2604.01699",
    archivePrefix = "arXiv",
    primaryClass = "gr-qc",
    doi = "10.1103/6x3q-pdz4",
    journal = "Phys. Rev. D",
    volume = "114",
    number = "6",
    pages = "064068",
    year = "2026"
}

@article{Gaddam:2020rxb,
    author = "Gaddam, Nava and Groenenboom, Nico and 't Hooft, Gerard",
    title = "{Quantum gravity on the black hole horizon}",
    eprint = "2012.02357",
    archivePrefix = "arXiv",
    primaryClass = "hep-th",
    doi = "10.1007/JHEP01(2022)023",
    journal = "JHEP",
    volume = "01",
    pages = "023",
    year = "2022"
}

@article{Fioravanti:2025bts,
    author = "Fioravanti, Davide and Rossi, Marco",
    title = "{Regular and Floquet bases for gauge and gravity theories: a non perturbative approach}",
    eprint = "2508.19960",
    archivePrefix = "arXiv",
    primaryClass = "hep-th",
    month = "8",
    year = "2025"
}

@article{Fioravanti:2023zgi,
    author = "Fioravanti, Davide and Gregori, Daniele",
    title = "{New Developments in $\mathcal {N}=2$ Supersymmetric Gauge Theories: from Integrability to Black Holes}",
    doi = "10.5506/APhysPolBSupp.16.5-A31",
    journal = "Acta Phys. Polon. Supp.",
    volume = "16",
    number = "5",
    pages = "31",
    year = "2023"
}

@article{Cipriani:2026myb,
    author = "Cipriani, Andrea and Fucito, Francesco and Heissenberg, Carlo and Morales, Jose Francisco and Russo, Rodolfo",
    title = "{{\textquotedblleft}Waveforms{\textquotedblright} at the horizon}",
    eprint = "2602.05766",
    archivePrefix = "arXiv",
    primaryClass = "gr-qc",
    doi = "10.21468/scipostphys.21.1.003",
    journal = "SciPost Phys.",
    volume = "21",
    number = "1",
    pages = "003",
    year = "2026"
}

@article{Rahman:2019bmk,
    author = "Rahman, Adel A. and Wald, Robert M.",
    title = "{Black Hole Memory}",
    eprint = "1912.12806",
    archivePrefix = "arXiv",
    primaryClass = "gr-qc",
    doi = "10.1103/PhysRevD.101.124010",
    journal = "Phys. Rev. D",
    volume = "101",
    number = "12",
    pages = "124010",
    year = "2020"
}

@article{Feleppa:2026inb,
	author = "Feleppa, Fabiano and Gaddam, Nava and Groenenboom, Nico",
	title = "{The black hole IR triangle for scalar QED}",
	eprint = "2611.33271",
	archivePrefix = "arXiv",
	primaryClass = "hep-th",
	month = "11",
	year = "2026"
}

@article{Cipriani:2025ikx,
    author = "Cipriani, Andrea and Di Russo, Giorgio and Fucito, Francesco and Morales, Jos{\'e} Francisco and Poghosyan, Hasmik and Poghossian, Rubik",
    title = "{Resumming post-Minkowskian and post-Newtonian gravitational waveform expansions}",
    eprint = "2501.19257",
    archivePrefix = "arXiv",
    primaryClass = "gr-qc",
    doi = "10.21468/SciPostPhys.19.2.057",
    journal = "SciPost Phys.",
    volume = "19",
    number = "2",
    pages = "057",
    year = "2025"
}

@article{Punturo:2010zz,
    author = "Punturo, M. and others",
    editor = "Ricci, Fulvio",
    title = "{The Einstein Telescope: A third-generation gravitational wave observatory}",
    doi = "10.1088/0264-9381/27/19/194002",
    journal = "Class. Quant. Grav.",
    volume = "27",
    pages = "194002",
    year = "2010"
}

@article{Alessio:2024onn,
    author = "Alessio, Francesco and Di Vecchia, Paolo and Heissenberg, Carlo",
    title = "{Logarithmic soft theorems and soft spectra}",
    eprint = "2407.04128",
    archivePrefix = "arXiv",
    primaryClass = "hep-th",
    doi = "10.1007/JHEP11(2024)124",
    journal = "JHEP",
    volume = "11",
    pages = "124",
    year = "2024"
}

@article{Fucito:2024wlg,
    author = "Fucito, Francesco and Morales, Jose Francisco and Russo, Rodolfo",
    title = "{Gravitational wave forms for extreme mass ratio collisions from supersymmetric gauge theories}",
    eprint = "2408.07329",
    archivePrefix = "arXiv",
    primaryClass = "hep-th",
    doi = "10.1103/PhysRevD.111.044054",
    journal = "Phys. Rev. D",
    volume = "111",
    number = "4",
    pages = "044054",
    year = "2025"
}

@article{Zeldovich:1974gvh,
    author = "Zel'dovich, Y. B. and Polnarev, A. G.",
    title = "{Radiation of gravitational waves by a cluster of superdense stars}",
    journal = "Sov. Astron.",
    volume = "18",
    pages = "17",
    year = "1974"
}

@article{Braginsky:1987kwo,
    author = "Braginsky, Vladimir B. and Thorne, Kip S.",
    title = "{Gravitational-wave bursts with memory and experimental prospects}",
    doi = "10.1038/327123a0",
    journal = "Nature",
    volume = "327",
    pages = "123--125",
    year = "1987"
}

@article{Choi:2019fuq,
    author = "Choi, Sangmin and Sandeep Pradhan, S. and Akhoury, Ratindranath",
    title = "{Supertranslation Hair of Schwarzschild Black Hole: A Wilson Line Perspective}",
    eprint = "1910.05882",
    archivePrefix = "arXiv",
    primaryClass = "hep-th",
    doi = "10.1007/JHEP01(2020)013",
    journal = "JHEP",
    volume = "01",
    pages = "013",
    year = "2020"
}

@article{Bhattacharjee:2020vfb,
    author = "Bhattacharjee, Srijit and Kumar, Shailesh and Bhattacharyya, Arpan",
    title = "{Displacement memory effect near the horizon of black holes}",
    eprint = "2010.16086",
    archivePrefix = "arXiv",
    primaryClass = "gr-qc",
    doi = "10.1007/JHEP03(2021)134",
    journal = "JHEP",
    volume = "03",
    pages = "134",
    year = "2021"
}

@article{Srivastava:2021uku,
    author = "Srivastava, Manu and Chen, Yanbei",
    title = "{Gravitational radiation close to a black hole horizon: Waveform regularization and the out-going echo}",
    eprint = "2108.01329",
    archivePrefix = "arXiv",
    primaryClass = "gr-qc",
    doi = "10.1103/PhysRevD.104.104006",
    journal = "Phys. Rev. D",
    volume = "104",
    number = "10",
    pages = "104006",
    year = "2021"
}

@article{Lo:2025lpo,
    author = "Lo, Rico K. L. and Yin, Yucheng",
    title = "{Near-horizon gravitational perturbations of rotating black holes}",
    eprint = "2512.07937",
    archivePrefix = "arXiv",
    primaryClass = "gr-qc",
    doi = "10.1103/bljh-l413",
    journal = "Phys. Rev. D",
    volume = "113",
    number = "6",
    pages = "L061505",
    year = "2026"
}

@article{Saha:2019tub,
    author = "Saha, Arnab Priya and Sahoo, Biswajit and Sen, Ashoke",
    title = "{Proof of the classical soft graviton theorem in $D$ = 4}",
    eprint = "1912.06413",
    archivePrefix = "arXiv",
    primaryClass = "hep-th",
    doi = "10.1007/JHEP06(2020)153",
    journal = "JHEP",
    volume = "06",
    pages = "153",
    year = "2020"
}

@article{Sahoo:2020ryf,
    author = "Sahoo, Biswajit",
    title = "{Classical Sub-subleading Soft Photon and Soft Graviton Theorems in Four Spacetime Dimensions}",
    eprint = "2008.04376",
    archivePrefix = "arXiv",
    primaryClass = "hep-th",
    doi = "10.1007/JHEP12(2020)070",
    journal = "JHEP",
    volume = "12",
    pages = "070",
    year = "2020"
}

@article{Sahoo:2021ctw,
    author = "Sahoo, Biswajit and Sen, Ashoke",
    title = "{Classical soft graviton theorem rewritten}",
    eprint = "2105.08739",
    archivePrefix = "arXiv",
    primaryClass = "hep-th",
    doi = "10.1007/JHEP01(2022)077",
    journal = "JHEP",
    volume = "01",
    pages = "077",
    year = "2022"
}

@article{Karan:2026jzs,
    author = "Karan, Debanjan and Khatun, Babli and Mahajan, Raghu and Sahoo, Biswajit and Sen, Ashoke",
    title = "{All-Orders Classical Soft Graviton Theorems in the Newtonian Limit and Beyond}",
    eprint = "2610.07134",
    archivePrefix = "arXiv",
    primaryClass = "hep-th",
    month = "10",
    year = "2026"
}

@article{Seraj:2026iwu,
    author = "Seraj, Ali",
    title = "{Horizon flux-balance laws in the multiscale perturbation}",
    eprint = "2608.10093",
    archivePrefix = "arXiv",
    primaryClass = "gr-qc",
    month = "8",
    year = "2026"
}

@article{toapCDHH,
	author = {Cipriani, Andrea and Donnay, Laura and Heissenberg, Carlo and Herres, Lorenzo},
	note = "To appear",
}

@article{Christodoulou:1991cr,
	title        = {{Nonlinear nature of gravitation and gravitational wave experiments}},
	author       = {Christodoulou, D.},
	year         = 1991,
	journal      = {Phys. Rev. Lett.},
	volume       = 67,
	pages        = {1486--1489},
	doi          = {10.1103/PhysRevLett.67.1486}
}

@article{Blanchet:1992br,
    author = "Blanchet, Luc and Damour, Thibault",
    title = "{Hereditary effects in gravitational radiation}",
    reportNumber = "IHES-P-92-42",
    doi = "10.1103/PhysRevD.46.4304",
    journal = "Phys. Rev. D",
    volume = "46",
    pages = "4304--4319",
    year = "1992"
}

@article{Ashtekar:2014zsa,
	title        = {{Geometry and Physics of Null Infinity}},
	author       = {Ashtekar, Abhay},
	year         = 2014,
	month        = 9,
	eprint       = {1409.1800},
	archiveprefix = {arXiv},
	primaryclass = {gr-qc},
	reportnumber = {IGC-14-9-1}
}

@article{Strominger:2014pwa,
	title        = {{Gravitational Memory, BMS Supertranslations and Soft Theorems}},
	author       = {Strominger, Andrew and Zhiboedov, Alexander},
	year         = 2016,
	journal      = {JHEP},
	volume       = {01},
	pages        = {086},
	doi          = {10.1007/JHEP01(2016)086},
	eprint       = {1411.5745},
	archiveprefix = {arXiv},
	primaryclass = {hep-th}
}

@article{Boersma:2020gxx,
    author = "Boersma, Oliver M. and Nichols, David A. and Schmidt, Patricia",
    title = "{Forecasts for detecting the gravitational-wave memory effect with Advanced LIGO and Virgo}",
    eprint = "2002.01821",
    archivePrefix = "arXiv",
    primaryClass = "astro-ph.HE",
    doi = "10.1103/PhysRevD.101.083026",
    journal = "Phys. Rev. D",
    volume = "101",
    number = "8",
    pages = "083026",
    year = "2020"
}

@article{Hubner:2019sly,
    author = {H{\"u}bner, Moritz and Talbot, Colm and Lasky, Paul D. and Thrane, Eric},
    title = "{Measuring gravitational-wave memory in the first LIGO/Virgo gravitational-wave transient catalog}",
    eprint = "1911.12496",
    archivePrefix = "arXiv",
    primaryClass = "astro-ph.HE",
    doi = "10.1103/PhysRevD.101.023011",
    journal = "Phys. Rev. D",
    volume = "101",
    number = "2",
    pages = "023011",
    year = "2020"
}

@article{Lasky:2016knh,
    author = "Lasky, Paul D. and Thrane, Eric and Levin, Yuri and Blackman, Jonathan and Chen, Yanbei",
    title = "{Detecting gravitational-wave memory with LIGO: implications of GW150914}",
    eprint = "1605.01415",
    archivePrefix = "arXiv",
    primaryClass = "astro-ph.HE",
    doi = "10.1103/PhysRevLett.117.061102",
    journal = "Phys. Rev. Lett.",
    volume = "117",
    number = "6",
    pages = "061102",
    year = "2016"
}

@article{Grant:2022bla,
    author = "Grant, Alexander M. and Nichols, David A.",
    title = "{Outlook for detecting the gravitational-wave displacement and spin memory effects with current and future gravitational-wave detectors}",
    eprint = "2210.16266",
    archivePrefix = "arXiv",
    primaryClass = "gr-qc",
    doi = "10.1103/PhysRevD.107.064056",
    journal = "Phys. Rev. D",
    volume = "107",
    number = "6",
    pages = "064056",
    year = "2023",
    note = "[Erratum: Phys.Rev.D 108, 029901 (2023)]"
}

@article{Gasparotto:2023fcg,
    author = "Gasparotto, Silvia and Vicente, Rodrigo and Blas, Diego and Jenkins, Alexander C. and Barausse, Enrico",
    title = "{Can gravitational-wave memory help constrain binary black-hole parameters? A LISA case study}",
    eprint = "2301.13228",
    archivePrefix = "arXiv",
    primaryClass = "gr-qc",
    doi = "10.1103/PhysRevD.107.124033",
    journal = "Phys. Rev. D",
    volume = "107",
    number = "12",
    pages = "124033",
    year = "2023"
}

@article{Goncharov:2023woe,
    author = "Goncharov, Boris and Donnay, Laura and Harms, Jan",
    title = "{Inferring Fundamental Spacetime Symmetries with Gravitational-Wave Memory: From LISA to the Einstein Telescope}",
    eprint = "2310.10718",
    archivePrefix = "arXiv",
    primaryClass = "gr-qc",
    doi = "10.1103/PhysRevLett.132.241401",
    journal = "Phys. Rev. Lett.",
    volume = "132",
    number = "24",
    pages = "241401",
    year = "2024"
}

@article{Inchauspe:2024ibs,
    author = "Inchausp{\'e}, Henri and Gasparotto, Silvia and Blas, Diego and Heisenberg, Lavinia and Zosso, Jann and Tiwari, Shubhanshu",
    title = "{Measuring gravitational wave memory with LISA}",
    eprint = "2406.09228",
    archivePrefix = "arXiv",
    primaryClass = "gr-qc",
    doi = "10.1103/PhysRevD.111.044044",
    journal = "Phys. Rev. D",
    volume = "111",
    number = "4",
    pages = "044044",
    year = "2025"
}

@article{Pasterski:2015tva,
    author = "Pasterski, Sabrina and Strominger, Andrew and Zhiboedov, Alexander",
    title = "{New Gravitational Memories}",
    eprint = "1502.06120",
    archivePrefix = "arXiv",
    primaryClass = "hep-th",
    doi = "10.1007/JHEP12(2016)053",
    journal = "JHEP",
    volume = "12",
    pages = "053",
    year = "2016"
}

@article{Donnay:2018ckb,
    author = "Donnay, Laura and Giribet, Gaston and Gonz{\'a}lez, Hern{\'a}n A. and Puhm, Andrea",
    title = "{Black hole memory effect}",
    eprint = "1809.07266",
    archivePrefix = "arXiv",
    primaryClass = "hep-th",
    reportNumber = "CPHT-RR021.042018",
    doi = "10.1103/PhysRevD.98.124016",
    journal = "Phys. Rev. D",
    volume = "98",
    number = "12",
    pages = "124016",
    year = "2018"
}

@article{Ashtekar:2024bpi,
    author = "Ashtekar, Abhay and Speziale, Simone",
    title = "{Null infinity as a weakly isolated horizon}",
    eprint = "2402.17977",
    archivePrefix = "arXiv",
    primaryClass = "hep-th",
    doi = "10.1103/PhysRevD.110.044048",
    journal = "Phys. Rev. D",
    volume = "110",
    number = "4",
    pages = "044048",
    year = "2024"
}

@article{Galoppo:2024vww,
    author = "Galoppo, Marco and Gaur, Rudeep and Harvey-Hawes, Christopher",
    title = "{Kerr-Newman memory effect}",
    eprint = "2407.15289",
    archivePrefix = "arXiv",
    primaryClass = "gr-qc",
    doi = "10.1103/PhysRevD.111.064041",
    journal = "Phys. Rev. D",
    volume = "111",
    number = "6",
    pages = "064041",
    year = "2025"
}

@article{Bhat:2024cyq,
    author = "Bhat, Sajad A. and Bhattacharjee, Srijit and Kapadia, Shasvath J.",
    title = "{Can the near-horizon black hole memory be detected through binary inspirals?}",
    eprint = "2406.15604",
    archivePrefix = "arXiv",
    primaryClass = "gr-qc",
    doi = "10.1103/c344-fm5w",
    journal = "Phys. Rev. D",
    volume = "112",
    number = "2",
    pages = "024068",
    year = "2025"
}

@article{Hawking:2016sgy,
    author = "Hawking, Stephen W. and Perry, Malcolm J. and Strominger, Andrew",
    title = "{Superrotation Charge and Supertranslation Hair on Black Holes}",
    eprint = "1611.09175",
    archivePrefix = "arXiv",
    primaryClass = "hep-th",
    doi = "10.1007/JHEP05(2017)161",
    journal = "JHEP",
    volume = "05",
    pages = "161",
    year = "2017"
}

@article{Agrawal:2025fsv,
    author = "Agrawal, Shreyansh and Charalambous, Panagiotis and Donnay, Laura",
    title = "{Null infinity as an inverted extremal horizon: Matching an infinite set of conserved quantities for gravitational perturbations}",
    eprint = "2506.15526",
    archivePrefix = "arXiv",
    primaryClass = "hep-th",
    doi = "10.21468/SciPostPhys.20.2.054",
    journal = "SciPost Phys.",
    volume = "20",
    number = "2",
    pages = "054",
    year = "2026"
}

@article{Donnay:2015abr,
    author = "Donnay, Laura and Giribet, Gaston and Gonzalez, Hernan A. and Pino, Miguel",
    title = "{Supertranslations and Superrotations at the Black Hole Horizon}",
    eprint = "1511.08687",
    archivePrefix = "arXiv",
    primaryClass = "hep-th",
    doi = "10.1103/PhysRevLett.116.091101",
    journal = "Phys. Rev. Lett.",
    volume = "116",
    number = "9",
    pages = "091101",
    year = "2016"
}

@article{Donnay:2016ejv,
    author = "Donnay, Laura and Giribet, Gaston and Gonz{\'a}lez, Hern{\'a}n A. and Pino, Miguel",
    title = "{Extended Symmetries at the Black Hole Horizon}",
    eprint = "1607.05703",
    archivePrefix = "arXiv",
    primaryClass = "hep-th",
    doi = "10.1007/JHEP09(2016)100",
    journal = "JHEP",
    volume = "09",
    pages = "100",
    year = "2016"
}

@article{Poisson:2009qj,
    author = "Poisson, Eric and Vlasov, Igor",
    title = "{Geometry and dynamics of a tidally deformed black hole}",
    eprint = "0910.4311",
    archivePrefix = "arXiv",
    primaryClass = "gr-qc",
    doi = "10.1103/PhysRevD.81.024029",
    journal = "Phys. Rev. D",
    volume = "81",
    pages = "024029",
    year = "2010"
}

\end{document}